\documentclass[11pt]{article}
\usepackage[margin=2.5cm]{geometry}
\usepackage{amsmath,amssymb,amsthm}
\usepackage{booktabs}
\usepackage{array}
\usepackage{graphicx}
\usepackage{enumitem}
\usepackage{xcolor}
\usepackage{tikz}
\definecolor{minoanred}{RGB}{150,45,30}
\newcommand{\greekkey}[2][black]{%
\begin{tikzpicture}[x=0.1cm,y=0.1cm,line width=0.7pt,line cap=rect,line join=miter,color=#1]
  \pgfmathtruncatemacro{\n}{#2-1}
  \draw (-2,0) -- (0,0) \foreach \k in {0,...,\n}{
    -- ++(0,3) -- ++(3,0) -- ++(0,-2) -- ++(-1,0) -- ++(0,1) -- ++(-1,0) -- ++(0,-2) -- ++(3,0)} -- ++(1,0);
\end{tikzpicture}}

\newcommand{\runningspiral}[2][black]{%
\begin{tikzpicture}[line width=0.7pt,line cap=round,color=#1]
  \def\R{0.22}\def\D{0.62}
  \pgfmathtruncatemacro{\n}{#2-1}
  \foreach \k in {0,...,\n}{
    \draw[domain=0:540,samples=120,smooth,variable=\s]
      plot ({\k*\D+\R*(1-\s/600)*cos(270+\s)},{\R*(1-\s/600)*sin(270+\s)});
    \draw[domain=0:540,samples=120,smooth,variable=\s]
      plot ({\k*\D+\R*(1-\s/600)*cos(90+\s)},{\R*(1-\s/600)*sin(90+\s)});
    \fill (\k*\D,0) circle (0.9pt);
  }
  \ifnum\n>0 \foreach \k in {1,...,\n}{
    \draw ({(\k-1)*\D},\R) .. controls +(0.45*\D,0) and +(-0.45*\D,0) .. ({\k*\D},-\R);
  }\fi
  \draw (0,-\R) .. controls +(-0.3*\D,0) and +(0.15*\D,0) .. (-0.45*\D,-0.25*\R);
  \draw ({\n*\D},\R) .. controls +(0.3*\D,0) and +(-0.15*\D,0) .. ({\n*\D+0.45*\D},0.25*\R);
\end{tikzpicture}}
\usepackage[colorlinks=true,linkcolor=blue!60!black,citecolor=blue!60!black,urlcolor=blue!60!black]{hyperref}
\usepackage[en-US,showseconds=false]{datetime2}
\setlist{itemsep=2pt,topsep=4pt}
\numberwithin{equation}{section}

\newcommand{\Z}{\mathbb{Z}}
\newcommand{\PP}{\mathbb{P}}

\newcommand{\PT}{\mathrm{PT}}
\newcommand{\DT}{\mathrm{DT}}
\newcommand{\GV}{\mathrm{GV}}
\newcommand{\ch}{\mathrm{ch}}

\newcommand{\cC}{\mathcal{C}}
\newcommand{\cO}{\mathcal{O}}
\newcommand{\cF}{\mathcal{F}}

\title{\vspace{-2cm}\includegraphics[width=0.22\textwidth]{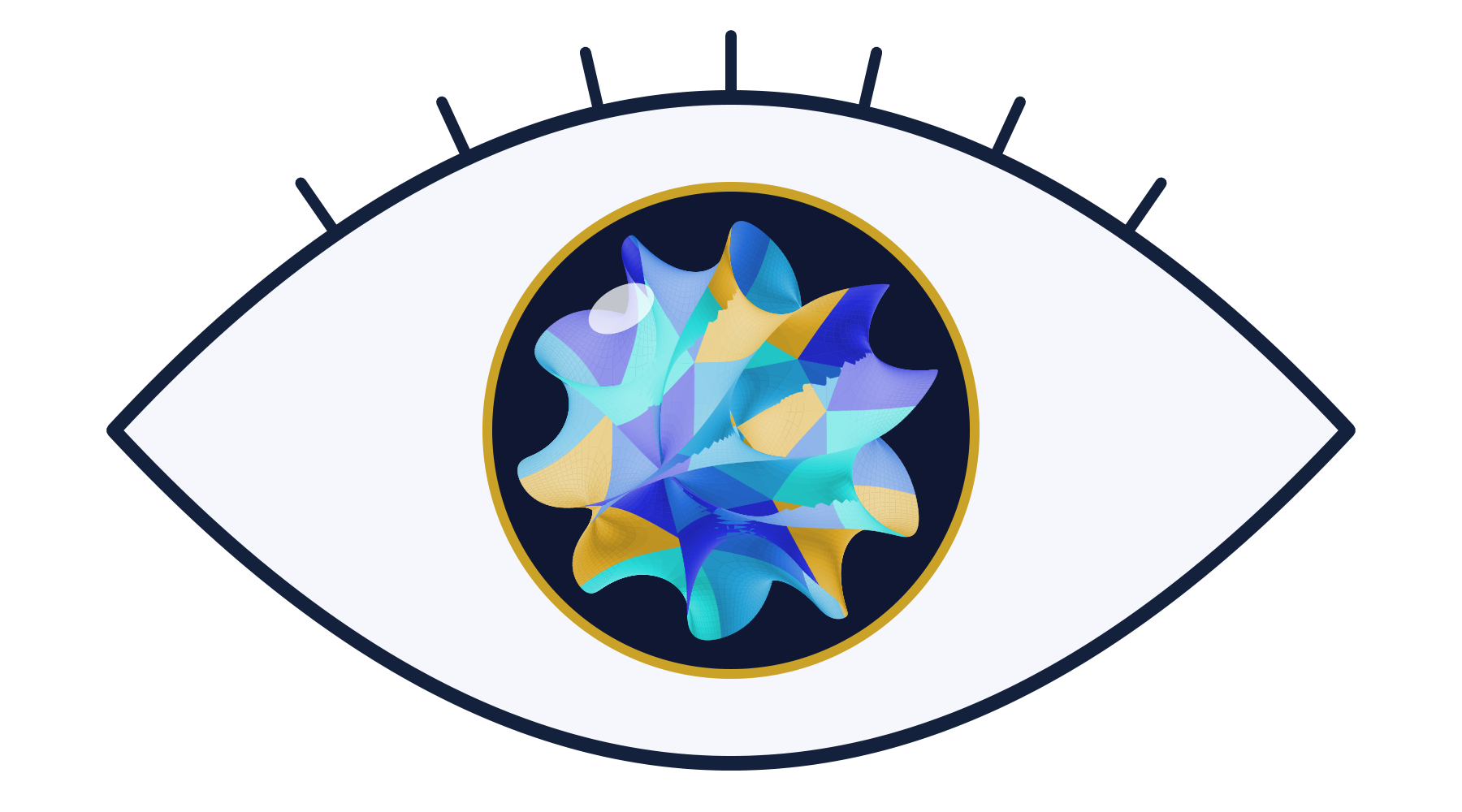}\\[2mm]
Pushing the boundaries: new MSW invariants \\ for compact Calabi--Yau threefolds
}
\author{Sergei Alexandrov$^{1}$, Soheyla Feyzbakhsh$^{2}$, 
Albrecht Klemm$^{3}$,\\[2mm]
Boris Pioline$^{4}$ and Thorsten Schimannek$^{5}$\\[7pt]
\emph{for the CYCLOPS Collaboration}\\[9pt]
\small $^1$ Laboratoire Charles Coulomb (L2C), Universit\'e de Montpellier, CNRS,\\
\small F-34095 Montpellier, France\\[2pt]
\small $^2$ Department of Mathematics, Imperial College London, London SW7 2AZ, United Kingdom\\[2pt]
\small $^3$ School of Mathematical and Physical Sciences, University of Sheffield,\\
\small Sheffield S3 7RH, United Kingdom\\[2pt]
\small $^4$ Sorbonne Universit\'e, CNRS, Laboratoire de Physique Th\'eorique et Hautes \'Energies (LPTHE),\\
\small 4 place Jussieu, F-75005 Paris, France\\[2pt]
\small $^5$ Institute for Theoretical Physics \& Department of Mathematics, Utrecht University,\\
\small 3584 CC Utrecht, The Netherlands}
\date{December 1, 2026}

\begin{document}
\maketitle

\begin{abstract}
We announce a series of new explicit results on enumerative invariants of compact Calabi--Yau threefolds, 
including Gopakumar--Vafa, Pandharipande--Thomas and Donaldson--Thomas invariants.
Our main target are rank 0 Donaldson-Thomas invariants, also called D4-D2-D0 indices or MSW invariants, which are expected to have precise mock modular properties, as a consequence of S-duality in string theory. We confirm these predictions on several examples of one-parameter CY threefolds at an unprecedented level of detail. 
Our method exploits an intricate set of rigorous wall-crossing relations between these invariants, as in previous works by the authors, with a number of significant extensions made possible by combining human expertise with publicly available AI models. 
In view of the strain induced by powerful AI models on the standard workflow in theoretical and mathematical physics, 
we adopt an unconventional way of communicating research by providing a condensed preview 
of some of our results in the present paper,  referring to several
companion drafts available in a Git repository, along with accompanying data and code. 
Although these drafts are not ready for publication yet, we have cross-checked all the claims. 
Along with this preview, we are setting up a new collaboration of physicists and mathematicians, called CYCLOPS, centered on the enumerative invariants of compact Calabi--Yau threefolds. 
Further results from the collaboration will be available on the same repository 
and released as standard scientific publications in due time. 
\end{abstract}

\newpage 

\tableofcontents

\section{Introduction}\label{sec:intro}

Bound states of D4, D2 and D0-branes in type IIA string theory on a Calabi--Yau (CY) threefold provide one of the best
controlled settings for the microscopic counting of black hole entropy. In M-theory they arise from an M5-brane wrapped
on a divisor, leading to a string in 5 dimensions, and are counted by the elliptic genus of the black string superconformal field theory (SCFT)  of Maldacena, Strominger and
Witten~\cite{Maldacena:1997de}. Their indices, known as D4-D2-D0 indices or MSW invariants, coincide with the Donaldson--Thomas (DT) invariants
counting semistable sheaves of rank zero supported on divisors. 
Beyond its central charge determining the asymptotic growth, the black string SCFT is poorly understood, 
nonetheless it predicts powerful modular constraints on D4-D2-D0 indices, which so far have no mathematical
explanation.
In particular, S-duality predicts that their generating series at fixed
D4-brane charge are vector-valued modular forms of weight $-\tfrac32$ when the charge is primitive~\cite{Maldacena:1997de,Gaiotto:2006wm,deBoer:2006vg,Alexandrov:2012au}, and mock modular forms of depth $r-1$ for $r$ units of charge, with a modular anomaly
fixed by the series of lower charges~\cite{Manschot:2010sxc,Alexandrov:2016tnf,Alexandrov:2018lgp,Alexandrov:2019rth} (see \cite{Alexandrov:2025sig} for a review). 
Testing these constraints probes the microscopic origin of black hole entropy beyond the regime of large charges, 
and connects the counting of curves, through Gopakumar--Vafa (GV) invariants, to the counting of sheaves.

A crucial fact that allows us to make such a test is that the space of vector-valued (mock)
modular forms of negative weight is finite-dimensional, and every such form is 
determined by its polar coefficients, i.e. the terms with negative powers of the expansion parameter $\mathrm{q}=e^{2\pi i\tau}$. 
For the unit D4-brane charge, the polar coefficients were first estimated for the quintic in \cite{Gaiotto:2006wm}
and then obtained for a few other one-parameter CYs in \cite{Gaiotto:2007cd,Collinucci:2008ht,VanHerck:2009ww}.
These results have been further generalized to the full set of the thirteen hypergeometric one-parameter models 
in \cite{Alexandrov:2022pgd} and led to candidate modular forms with integer coefficients for ten of
them. 

However, the methods employed in these works are hard to extend to other classes of CY threefolds and 
they even produced conflicting results.
A more rigorous and systematic approach has been proposed in \cite{Alexandrov:2023zjb}.
It is based on wall-crossing in the space of generalized stability conditions introduced by Bridgeland \cite{Bridgeland:2006bzr}
and a Bogomolov--Gieseker type inequality conjectured by Bayer, Macr\`\i\ and
Toda~\cite{Bayer:2011xb}, a version of which has now been proven for all CY
threefolds~\cite{Li:2026frob,Rekuski:2026gbmt}.
Using these tools, Toda~\cite{Toda:2011aa} and Feyzbakhsh and
Thomas~\cite{Feyzbakhsh:2023dvv,Feyzbakhsh:2021rcv,Feyzbakhsh:2021nds,Feyzbakhsh:2022ydn} showed that rank-zero DT invariants 
can be expressed through Pandharipande--Thomas (PT) invariants, which in turn
can be related to Gopakumar--Vafa (GV) invariants by means of the MNOP formula \cite{Maulik:2003rzb,Maulik:2004txy,Pandharipande:2012re}. 
Combined with GV invariants obtained by direct integration of the holomorphic anomaly
equations~\cite{Bershadsky:1993cx,Yamaguchi:2004bt,Huang:2006hq}, these relations allowed \cite{Alexandrov:2023zjb}
to rigorously determine the polar terms for 11 hypergeometric models, confirmed modularity, 
and in turn supplied boundary conditions that pushed direct
integration to higher genus. 
Further examples including free quotients of hypergeometric models and two-parameter K3-fibered threefolds
have been treated in \cite{McGovern:2024kno} and \cite{Doran:2024kcb}, respectively.
Furthermore, the mock modular series with two units of D4-brane charge were
obtained in the same way for the decantic and octic threefolds~\cite{Alexandrov:2023ltz}, and the modular anomaly
equations were solved in the one-parameter case for arbitrary D4-brane charge in~\cite{Alexandrov:2024wla}. 

In this paper we announce four new results in this program. They are stated here in condensed form,
while the details are given in preliminary drafts available together with the relevant data and code in a public
repository~\cite{CYCLOPS:repo}.

\paragraph{Rank 1 MSW invariants for the double cover of $B_5$~\cite{CYCLOPS:aesz51}.} 
Our first result concerns the double cover of the
quintic del Pezzo threefold $B_5$ branched along a quartic section. The periods of its mirror are governed by the
operator \#51 in the AESZ database of CY operators~\cite{Almkvist:2005qoo}, which is not hypergeometric: beyond the point
of maximal unipotent monodromy at $z=0$, it has a pair of conifold points and a point at
infinity with monodromy of order four. We apply an optimized method of direct integration, based on a new reduced recursion
for the topological string partition function presented in a separate draft~\cite{CYCLOPS:reduced}, to compute its GV
invariants up to genus 60~\cite{CYCLOPS:aesz51}. Using the method of~\cite{Alexandrov:2023zjb}, these fix all nineteen polar coefficients of the generating
series with one unit of D4-brane charge, more than the dimension of the space of modular forms with the same polar
structure. A unique modular form matches them, as well as all non-polar coefficients computed independently, and its
predictions are confirmed by counting curves on the del Pezzo threefold~\cite{CYCLOPS:aesz51}.

\paragraph{Filling the conifold gap for $X_{3,2,2}$~\cite{CYCLOPS:x322}.} 
Our second result concerns the complete
intersection $X_{3,2,2}$ of a cubic and two quadrics in $\PP^6$. With the previously known boundary conditions and
known curve data, the direct integration has been carried out to genus 14~\cite{Huang:2006hq,Alexandrov:2023zjb}.
One limiting factor was that at a pseudo-hybrid point at infinity the free energies develop a singularity and a conjectural closed formula has only been known for the leading polar coefficient~\cite{Huang:2006hq}.
It is known from the conifold, where the mass of a single hypermultiplet vanishes, that such singularities are associated
with states that become light in the limit but have been integrated out in the effective theory~\cite{Strominger:1995cz,Vafa:1995ta,Ghoshal:1995wm}.
Aspinwall and Plesser proposed that an entire $SU(2)$ gauge sector becomes light at the pseudo-hybrid point of $X_{3,2,2}$~\cite[\S4.3]{Aspinwall:2009qy}.
We identify its matter content from branes associated with the seven degenerate quadrics of the pencil, obtaining an infrared-free $\mathcal N=2$
$SU(2)$ theory with seven fundamental hypermultiplets. We propose formulae for all of the singular coefficients
from protected gauge instantons. The resulting GV invariants, together with sheaf-theoretic computations and
wall-crossing, determine the modular generating series with one unit of D4-brane charge. This series
then supplies the final boundary condition needed to reach genus 42~\cite{CYCLOPS:x322}.

\paragraph{Rank 2 MSW invariants for the quintic threefold~\cite{CYCLOPS:h2polarX5}.} 
Our third result concerns the quintic threefold $X_5$, the
best studied compact CY threefold, for which the generating series with one unit of D4-brane charge was first determined
in~\cite{Gaiotto:2006wm}. The series with two units is a mock modular form of depth one, fixed by its 36 polar
coefficients. Following each D4-D2-D0 charge through the space of tilt stability conditions down to an empty chamber,
using only the Bogomolov--Gieseker type inequalities proven for the quintic~\cite{Li:2018rlj,Xu:2025bg}, we obtain a
closed formula for every polar coefficient in terms of DT and PT invariants. Each wall crossed on
the way describes a bound state of D6 and anti-D6-branes. Most polar coefficients count two-centre D6-anti-D6 bound
states, as anticipated in~\cite{Denef:2007vg,Alexandrov:2022pgd}, while the others receive contributions from
multi-centre configurations, such as a pair of D6-branes at threshold bound to two anti-D6-branes. The polar coefficients satisfy the single constraint imposed by mock modularity and fix the generating series
uniquely. It predicts integral integer DT invariants as it should, and  four of its non-polar are checked independently using wall-crossing.

\paragraph{Rank 3 MSW invariants for $X_{10}$~\cite{CYCLOPS:h3}.} 
Our fourth result is the first test of depth-two mock
modularity on a compact threefold: the generating series with three units of D4-brane charge on the decantic. 
To find this series, we improve the range of validity of the wall-crossing formulae from 
\cite{Alexandrov:2023zjb,Alexandrov:2023ltz} and extend them to allow D4-D2-D0 constituents of arbitrary charge.
Then we apply the new relations to the set of GV invariants up to genus 95, 
computed using the boundary conditions supplied by the generating series with one and two units of D4-brane charge
found in the previous works.
Proceeding by iterations, we are able to find all eleven polar terms of the generating series.
This fixes a unique mock modular form of the type predicted
in~\cite{Alexandrov:2024wla}, built from the series of lower charges, Hurwitz class numbers and $SU(3)$ Vafa--Witten
invariants of $\PP^2$~\cite{Manschot:2017xcr}. Several non-polar coefficients can also be obtained
using wall-crossing and agree with the expansion of the mock modular form~\cite{CYCLOPS:h3}.

\medskip

Taken together, these results confirm the predictions of S-duality in new and more demanding situations, and provide new boundary conditions for topological strings on compact CY threefolds.

\vskip 0.6cm

\begin{center}
\greekkey{5}
\end{center}
\smallskip

These results became possible thanks to publicly available AI models, used under the close direction and scrutiny of the
authors. AI tools allowed us to overcome computational bottlenecks by developing efficient code, as in the direct
integration for the double cover of the del Pezzo threefold; to identify relevant patterns, as in the boundary behaviour of
the topological string on $X_{3,2,2}$; and to extend significantly the range of validity of the wall-crossing theorems,
as needed for two units of D4-brane charge on the quintic, or three units of D4-brane charge on the decantic.

These tools also have a flip side. They produce in a few weeks results that not long ago would have taken months of work,
while understanding, checking and presenting these results, and taking responsibility for them, takes as much time as
before. In particular, in situations when several groups hold large bodies of results on overlapping questions, 
each can either take the time to vet its results or release them as soon as possible to avoid being scooped. 
Whereas for the field as a whole the first option is
better, for each group separately the second is safer. 
This prisoner-like dilemma, if left unchecked, 
could end up filling the literature with results whose status is unclear, sometimes even to their authors. 

To deal with this issue, we propose to separate the announcement of results from their final publication. 
Hence, this paper records our main results in condensed form, referring to preliminary drafts available on a public repository \cite{CYCLOPS:repo}, each of them carrying a permanent {\tt Zenodo} identifier, along with supporting data\footnote{The repository includes tables of GV, PT and DT  invariants, 
superseding the previous webpage
{\tt http://www.th.physik.uni-bonn.de/Groups/Klemm/data.php}.
We like to call it the {\tt NCYCLOPedia}. }
and code. These drafts are not yet polished
but the results therein have been cross-checked and their presentation has been elaborated. 
Moreover, each draft makes it explicit which statements are proven and which are conjectural, and how the output of AI tools was checked. 
Further checking, explanation and proof can then proceed under less time pressure, 
until the document is ready for publication, as a full-fledged article or a technical note. 

To pursue this program we have set up CYCLOPS (Calabi--Yau Counts: Links Of Physics and Sheaves), a small collaboration
of physicists and mathematicians centered on the enumerative invariants of compact CY
threefolds.\footnote{The Cyclops in Homer's \emph{Odyssey} were voracious giants of tremendous strength, not unlike present-day AI tools. Undisturbed, Cyclops are peaceful shepherds. Like Ulysses in Polyphemos' cave, we intend to use the giant's strength without being devoured by it. Researchers who would like to join our effort are welcome to visit \cite{CYCLOPS:repo} and contact us.} 
Its further results will be posted on the same repository once they reach a satisfactory level of internal vetting and presentation,
and released as standard scientific publications in due time. The data and code are open, and independent results that
overlap with ours are welcome as cross-checks.

\medskip 

Section~\ref{sec:methods} reviews the methods from our previous works~\cite{Alexandrov:2023zjb,Alexandrov:2023ltz}, along with a significant improvement of the direct integration algorithm and  of the wall-crossing theorem.
The four new results are presented in Sections~\ref{sec:aesz51},
\ref{sec:x322}, \ref{sec:h2x5} and~\ref{sec:h3}. Section~\ref{sec:discussion} discusses further directions.

\section{Methods}\label{sec:methods}

All presented results rely on the same chain of relations: GV invariants are computed by direct integration of the
holomorphic anomaly equations, then translated into PT invariants, which in turn are related to MSW invariants by wall-crossing, while
modularity fixes the generating series of MSW invariants from finitely many of its coefficients. Conversely, a known
generating series supplies new boundary conditions for the holomorphic anomaly equations 
that push direct integration further. We recall the main steps for a
CY threefold $X$ with $\mathrm{Pic}(X)=\Z H$ and $\kappa=H^3$, and outline a couple of technical improvements which were key for the new results.  

\subsection{Direct integration}\label{sec:methods-di}

The holomorphic limit of the topological string free energy 
\begin{equation}
\cF(\lambda,t)=\sum_{g\ge0}\lambda^{2g-2}\cF^{(g)}(t),
\qquad	
\cF^{(g)}(t) = \lim_{{\bar t} \rightarrow -i \infty} F^{(g)}(t,\bar t),
\end{equation} 
where $t$ is the complexified K\"ahler parameter,
admits near the large volume point the Gopakumar--Vafa expansion~\cite{Gopakumar:1998ii,Gopakumar:1998jq}.
It expresses $\cF(\lambda,t)$ in terms of integer GV invariants $\GV^{(g)}_d$,
\begin{equation}\label{eq:GV}
\cF(\lambda,t)=\sum_{g\ge0}\sum_{d\ge1}\sum_{k\ge1}\frac{\GV^{(g)}_d}{k}\left(2\sin\frac{k\lambda}2\right)^{2g-2}Q^{kd}
+\dots,\qquad Q=e^{2\pi it},
\end{equation}
where the dots denote the classical and constant map contributions. 
On the other hand, on the mirror side, the non-holomorphic free energies $F^{(g)}$ are functions on the complex structure moduli
space, parametrized by $z$, and are subject to the holomorphic anomaly equations~\cite{Bershadsky:1993cx}
\begin{equation}\label{eq:BCOV}
\partial_{\bar z}F^{(g)}=\frac12\,\bar C_{\bar z}^{zz}\left(D_zD_zF^{(g-1)}+\sum_{h=1}^{g-1}D_zF^{(h)}D_zF^{(g-h)}\right),
\qquad g\ge2 .
\end{equation}
According to \cite{Yamaguchi:2004bt}, $F^{(g)}$ is a polynomial in a finite set of generators, the
propagators, whose derivatives close on themselves, with coefficients being rational functions of $z$. 
Eq.~\eqref{eq:BCOV} then fixes $F^{(g)}(z,\bar z)$ recursively, up to a holomorphic ambiguity $f_g(z)$, 
a rational function with poles of bounded order at the
singular points of the Picard--Fuchs operator. It is parametrized by finitely many coefficients 
which have to be fixed by various boundary conditions. The standard set of conditions includes 
the constant map contribution at large volume, 
regularity at points of finite monodromy, the gap condition at a
conifold point~\cite{Huang:2006hq},
\begin{equation}\label{eq:gap}
F^{(g)}=\frac{(-1)^{g-1}B_{2g}}{2g(2g-2)\,t_c^{2g-2}}+O(t_c^0),
\end{equation}
where $t_c$ is the vanishing period, and the vanishing of GV invariants beyond the
Castelnuovo bound, $\GV^{(g)}_d=0$ for $g>1+\cC(d)$, where the function $\cC(d)$ in the one-parameter case takes the form \cite{Liu:2022agh,Alexandrov:2023zjb}
\begin{equation}\label{eq:Cast}
\cC(d)=\frac{d^2}{2\kappa}+\frac{d}{2}.
\end{equation}
The resulting solution $F^{(g)}(z,\bar z)$ of the holomorphic anomaly, 
after applying the mirror map and taking the holomorphic limit, then allows to read off the GV invariants of genus $g$.
However, the number of unknowns grows in $g$ faster then the total number of the above conditions. 
Therefore, direct integration stops at a maximal genus $g_{\max}$, which depends on the
singularity structure, unless further boundary data are available.

\medskip

\paragraph{Reduced recursion.} In practice, reaching $g_{\max}$ is often limited by computer resources, since the source term in
\eqref{eq:BCOV} involves the amplitudes of all lower genera, which must be computed and kept in memory. For one-parameter
models, this cost can be greatly reduced~\cite{CYCLOPS:reduced}. Since the holomorphic anomaly equations are linear in the topological string
partition function $Z=\exp\big(\sum_{g\ge2}\lambda^{2g-2}F^{(g)}\big)$~\cite{Bershadsky:1993cx}, they become a linear
first-order system for its coefficients in the polynomial ring of~\cite{Yamaguchi:2004bt}, with coefficients that only
depend on genus-one data. The dependence on one of the three propagators is then fixed algebraically, and the remaining
equations close on polynomials in the other two. Each genus thus costs a fixed number of operations on polynomials in two
variables, while the boundary conditions are imposed exactly as before. This reduced recursion allows direct integration
to be pushed to much higher genus than the original algorithm. We refer to the preliminary draft~\cite{CYCLOPS:reduced}
for details on its implementation and benchmarks. A preliminary implementation 
of the reduced recursion for the hypersurface $X_{18}(1,1,1,6,9)$, one of the simplest examples of two-parameter CY threefolds~\cite{Candelas:1994hw}, is provided in~\cite{CYCLOPS:x18-elliptic}.

\subsection{From GV to PT invariants}\label{sec:methods-pt}

Pandharipande--Thomas invariants $\PT(d,m)$ count stable pairs $\cO_X\to F$, with $F$ a pure one-dimensional sheaf of
degree $\ch_2(F)\cdot H=d$ and $\chi(F)=m$~\cite{Pandharipande:2007kc}. 
From the physical viewpoint, they count D6-D4-D2-D0 bound states of charge $(-1,0,-d+\frac{c_2}{24},-m)$.
The correspondence conjectured by Maulik,
Nekrasov, Okounkov and Pandharipande~\cite{Maulik:2003rzb,Pandharipande:2007kc,Pandharipande:2007qu} and proven for the
quintic and other complete intersections in \cite{Pandharipande:2012re}, identifies their generating function with the
exponential of~\eqref{eq:GV},
\begin{equation}\label{eq:GVPT}
\sum_{d,m}\PT(d,m)\,y^m\,Q^d=\exp\Biggl(\sum_{g,d,k}\frac{\GV^{(g)}_d}{k}\Big(2\sin\frac{k\lambda}2\Big)^{2g-2}Q^{kd}\Biggr),
\qquad y=-e^{i\lambda}.
\end{equation}
It allows to determine PT invariants from GV invariants and {\it vice versa}.
At fixed degree, $\PT(d,m)$ vanishes for $m$ below a Castelnuovo-type bound $-\cC(d)$, and involves the GV
invariants of degree $d$ only through those of genus $g\ge1-m$. 
This implies that PT invariants near the bound are determined by GV
invariants of the highest genera, and conversely.

\subsection{MSW invariants and modularity}\label{sec:methods-msw}

A D4-D2-D0 charge with D4-brane charge\footnote{We often abuse terminology and  refer to the D4-brane charge $r$ as the rank, but only when the D6-brane charge $\ch_0$ vanishes. This is because the D4-brane worldvolume supports a $U(r)$ gauge bundle. }
 $r$ is a rank-zero class $\gamma=(0,rH,\ch_2,\ch_3)$. Its MSW invariant is the
generalized DT invariant $\bar\Omega_H(\gamma)$ of Joyce and Song~\cite{Joyce:2008pc}, which counts $H$-Gieseker
semistable\footnote{In general, MSW invariants count semi-stable sheaves in the
large volume attractor chamber; for threefolds with one-dimensional Picard lattice, 
this is the 
same as counting $H$-Gieseker semistable sheaves. }
 sheaves of class $\gamma$ and is a rational number, related to integer invariants by
$\bar\Omega(\gamma)=\sum_{k|\gamma}\Omega(\gamma/k)/k^2$. 
It is  invariant under tensoring with $\cO(H)$ and depends only
on $r$, on the residue class $\mu\in\Z/\kappa r\Z$ of the D2-brane charge, and on the invariant D0-brane charge $\hat q_0$, 
\begin{equation}\label{eq:q0hat}
\hat q_0=\ch_3-\frac{(\ch_2\cdot H)^2}{2\kappa r}+\frac{c_2 r}{24}\, ,
\end{equation}
where $c_2=c_2(X)\cdot H$. The BPS index $\bar\Omega_{r,\mu}(\hat q_0)$ is then
invariant under $\mu\to\mu+\kappa r$ by spectral flow, $\mu\to -\mu$ by derived duality, and vanishes unless $\hat q_0 \le\ 
\hat q_0^{\max}=\frac{1}{24}\, (\kappa r^3+c_2 r)$. 

The  generating series of MSW invariants 
\begin{equation}\label{eq:hrmu}
h_{r,\mu}(\tau)=\sum_{\hat q_0\le\hat q_0^{\max}}\bar\Omega_{r,\mu}(\hat q_0)\,\mathrm{q}^{-\hat q_0},
\qquad \mathrm{q}=e^{2\pi i\tau},
\end{equation}
is predicted by S-duality to possess nice modular properties. More precisely, for $r=1$, $h_{1,\mu}$ is a
vector-valued modular form of weight $-\frac32$, with a multiplier system fixed by 
$\kappa$ and $c_2$~\cite{Maldacena:1997de,Gaiotto:2006wm,deBoer:2006vg,Alexandrov:2012au}. 
Since the weight is negative, it is determined by its finitely many polar coefficients, those with $\hat q_0>0$.
Importantly, in general, the number of polar terms is larger than the dimension of the space of such modular forms. 
On the other hand, for $r>1$, $h_{r,\mu}$ is a mock modular form of
depth $r-1$ with a specific modular anomaly~\cite{Manschot:2010sxc,Alexandrov:2016tnf,Alexandrov:2018lgp}.
It is characterized by the condition that there exist
non-holomorphic functions $R^{(r_1,\dots,r_n)}_{\mu,\mu_1,\dots,\mu_n}$,
which have been explicitly constructed in \cite{Alexandrov:2018lgp} in terms of indefinite theta series 
and further simplified in \cite{Alexandrov:2024jnu},
such that the completion
\begin{equation}\label{eq:completion}
\widehat h_{r,\mu}(\tau,\bar\tau)=h_{r,\mu}(\tau)+\sum_{n\ge2}\ \sum_{r_1+\dots+r_n=r}\ \sum_{\mu_1,\dots,\mu_n}
R^{(r_1,\dots,r_n)}_{\mu,\mu_1,\dots,\mu_n}(\tau,\bar\tau)\prod_{i=1}^nh_{r_i,\mu_i}(\tau)
\end{equation}
transforms as a modular form of weight $-\frac32$. Given the generating series of lower D4-brane charges,
this condition fixes $h_{r,\mu}$ up to a modular form, 
and a consistent set of solutions for any $r$, parametrized by modular ambiguities at all $r'\le r$, 
was found in~\cite{Alexandrov:2024wla}.
Each modular ambiguity can again be fixed by the polar coefficients of the corresponding generating series.  
Thus, for all D4-brane charges, the problem of finding the generating series of MSW invariants 
boils down to the problem of computing the polar terms.

\subsection{Wall-crossing in tilt stability}\label{sec:methods-wc}

Let us consider a CY threefold satisfying the Bogomolov--Gieseker type inequality conjectured by Bayer, Macr\`\i\ and
Toda (BMT), which imposes a bound on Chern classes of 
non-vanishing DT invariants~\cite{Bayer:2011xb}.\footnote{For CY threefolds, 
	the BMT inequality in its original form was proven for the quintic and a
	few other examples~\cite{Li:2018rlj}, and a $\Gamma$-deformed version, which suffices for the wall-crossing arguments
	below, has recently been proven for all CY threefolds~\cite{Li:2026frob,Rekuski:2026gbmt}.}
In this case, it turns out that DT invariants of any rank, including rank zero, are determined by rank-one DT or PT invariants~\cite{Feyzbakhsh:2023dvv,Feyzbakhsh:2021rcv,Feyzbakhsh:2021nds}, hence, through~\eqref{eq:GVPT}, by GV invariants. 
This result has been achieved, following Toda~\cite{Toda:2011aa}, by studying wall-crossing in the space of 
the so-called tilt stability conditions $\nu_{b,w}$, which appear as the first step in the
construction of Bridgeland stability conditions on threefolds~\cite{Bayer:2011xb}. 
They are parametrized by two real parameters $b$ and $w$ belonging to the region 
$U=\{(b,w):w>\frac{b^2}2\}$ above a parabola\footnote{Setting $w=\frac12(b^2+t^2)$ with
$t>0$ maps $U$ to the upper half-plane of $b+it$, which plays the role of the complexified K\"ahler parameter. There, the
walls for a class of non-zero rank or non-zero degree become nested semicircles centred on the real axis, as for
Bridgeland stability conditions on complex surfaces.} and involve only $\ch_{\leq 2}$, 
so that the stability condition is insensitive to the D0-brane charge $\ch_3$. 
This is why their chamber structure is much simpler than that of the physical $\Pi$-stability: 
for a given class $v$, the walls are segments of straight lines passing through a fixed point $\varpi(v)$ of 
the $(b,w)$ plane (for rank zero, $\varpi(v)=\infty$ where the walls are parallel), 
so that they never intersect inside $U$. Moreover, for suitable Chern classes the BMT
inequality~\cite{Bayer:2011xb,Li:2026frob,Rekuski:2026gbmt} forbids semistable objects of class $v$ below a certain line. 
This gives rise to an empty chamber, in which the DT invariant vanishes, and implies 
that the same invariant at large volume where $w\to\infty$ 
can be obtained as the sum of its jumps across the finitely many walls in between.
Importantly, in this limit the $\nu_{b,w}$-stability asymptotes the physical $\Pi$-stability
condition and therefore the corresponding DT invariants reproduce the ones we are interested in
such as MSW and PT invariants. 

One of the key insights of our previous work~\cite{Alexandrov:2023zjb} is to apply this strategy
not to the rank-zero classes defining MSW invariants appearing in the generating series, 
but rather to classes of rank $-1$, i.e. anti-D6-brane with D2 and D0 charges, 
$v=(-1,0,\beta,-m)$ with $\beta\cdot H=d$, whose invariant at large volume is $\PT(d,m)$. When $m$ is
sufficiently negative compared to $d$, every wall above the empty chamber corresponds to a splitting of $v$ into an
object of rank $-1$ with smaller charges, which is of PT type up to a twist by a line bundle, and D4-D2-D0 bound states. 
The jump is then given by the wall-crossing formula of Joyce--Song and Kontsevich--Soibelman~\cite{Joyce:2008pc,Kontsevich:2008fj}
in its semi-primitive form. 

When all D4-D2-D0 factors carry only one unit of D4-brane charge, the result is Theorem~1
of~\cite{Alexandrov:2023zjb} which states that
\begin{equation}\label{eq:thm1}
\PT(d,m)=\sum_{(d',m')}(-1)^{\chi_{d',m'}}\,\chi_{d',m'}\,\PT(d',m')\,\Omega_{1,\mu}(\hat q_0),
\end{equation}
where the sum runs over a finite set of lower charges $(d',m')$, $\chi_{d',m'}$ is the Euler form between the two
constituents, $\mu\equiv d-d'$ modulo $\kappa$, and $\hat q_0$ is determined by $(d,m,d',m')$. It holds when
$-\frac{3m}{2d}>f(\frac d\kappa)$, for an explicit function $f$ determined by the BMT inequality. 

\paragraph{Higher rank version of the wall-crossing theorem.} 
For larger $d$ or less negative $m$, walls with D4-D2-D0 factors of higher D4-brane charge appear. 
This leads to a generalization of \eqref{eq:thm1} which can be written as
\begin{equation}\label{eq:thmr}
\PT(d,m)=\sum_{\rm walls}\ \sum_{k\ge1}\frac{(-1)^{k+1}}{k!}\sum_{\alpha_1,\dots,\alpha_k}
\left(\prod_{i=1}^k(-1)^{\chi_i}\,\chi_i\,\bar\Omega_{r_i,\mu_i}(\hat q_{0,i})\right)P(v'),
\end{equation}
where on each wall $v$ splits into a rank $-1$ object of class $v'$ 
and mutually local rank-zero factors $\alpha_i$ of D4-brane charges
$r_i$, $\chi_i$ is the Euler form between $v'$ and $\alpha_i$, and $P(v')$ is the DT invariant 
of the rank $-1$ factor on the wall.
It can be expressed recursively through PT invariants of equal or lower degrees. 
Eq.~\eqref{eq:thm1} is the case where $k=r_1=1$. 
The version with $k$ and $\sum_ir_i\le2$ was established in~\cite{Alexandrov:2023ltz}. In~\cite{CYCLOPS:h3} we extend it
allowing walls whose D4-D2-D0 factors carry a total D4-brane charge $\sum_ir_i\le r$, for any $r\ge1$, with an enlarged range
of validity. 

To formulate the conditions for \eqref{eq:thmr} to hold, let us define
\begin{equation}\label{eq:xalpha}
x=\frac d\kappa,\qquad \alpha=-\frac{3m}{2d},\qquad b_\pm=\alpha\pm\sqrt{\alpha^2-2x},
\end{equation}
so that the BMT bound for $v$ is the line $w=\alpha b-x$, which meets the parabola $\partial U$ at $b=b_\pm$. The walls
on which $v$ loses factors of total D4-brane charge $c$ are labelled by the degree $d'$ of the rank $-1$ factor. 
Assuming the BMT inequality, a relation of the form \eqref{eq:thmr} then holds, with walls of total D4-brane charge
$c\le r$, provided that
\begin{itemize}
\item[(i)] $x>r^2$ and $\alpha>\frac32\sqrt x$, which ensure that on every wall $v$ 
splits into an object of rank $-1$ and objects of rank zero, without factors of positive rank;
\item[(ii)] $b_-<r+2$, which ensures that no wall has total D4-brane charge larger than $r+1$;
\item[(iii)] for each $c=1,\dots,r$, there is no $d'\in\Z_{\ge0}$ with
\begin{equation}
	(r+1-c)\left(\frac x{r+1}-\frac c2\right)<\frac{d'}{\kappa}\le x+\frac{c^2}2-c\alpha,
\end{equation} 
which ensures that every wall above the BMT bound meets the line
$b=r+1$ inside $U$, where the invariant $P(v')$ is computed recursively;
\item[(iv)] a further technical condition, which excludes walls of total D4-brane charge $r+1$~\cite{CYCLOPS:h3}.
\end{itemize}

The relevance of the wall-crossing formula \eqref{eq:thmr} to our problem comes from the observation that 
the term where $k=1$, $r_1=r$ and $v'$ is the class of the trivial stable pair,
i.e. $v'=e^D(-1,0,0,0)$, isolates one MSW invariant, whose invariant D0-brane charge is fixed by $(d,m)$.
One can show that all other terms involve PT invariants of degree $d'<d$ and MSW invariants of larger $\hat q_0$ 
or lower D4-brane charge. 
These relations can thus be solved recursively for the coefficients of $h_{r,\mu}$ expressing them
through PT invariants and MSW invariants of smaller charges.\footnote{It is useful to note that 
a formula expressing MSW invariants in terms of products of PT and DT invariants, counting D6-anti-D6
bound states, is also available, but its applicability is limited to the most polar terms~\cite{Feyzbakhsh:2022ydn}.} 
Since the MSW invariant
isolated in this way can have either sign of $\hat q_0$, they give access not only to the polar coefficients but also to
non-polar ones, which allows us to test modularity by comparing them with the expansion of predicted (mock) modular forms. 
Conversely, once $h_{r,\mu}$ is known, they predict PT and hence GV invariants beyond the reach
of direct integration, which supply new boundary conditions~\cite{Alexandrov:2023zjb}. 
The application of this algorithm to $X_{10}$ is described in Section~\ref{sec:h3}.

\section{Rank 1 MSW invariants for the double cover of $B_5$}\label{sec:aesz51}

In this section, we determine the generating series of rank 1 MSW invariants for a simply connected one-parameter threefold of
non-hypergeometric type, using GV invariants obtained by an optimized version of direct
integration~\cite{CYCLOPS:aesz51}.

\subsection{Geometry and mirror}\label{sec:aesz51-geom}

The quintic del Pezzo threefold $B_5=\mathrm{Gr}(2,5)\cap\PP^6$ is a Fano threefold of index two, with
$-K_{B_5}=2H_B$ and $H_B^3=5$. Let $X$ be the double cover of $B_5$ branched along a smooth surface $S$ in the linear
system $|4H_B|=|{-2K_{B_5}}|$. Then $X$ is a CY threefold with Picard group generated by the pull-back $H$ of
$H_B$, and
\begin{equation}\label{eq:aesz51-top}
\kappa=H^3=10,\qquad c_2(X)\cdot H=64,\qquad \chi(X)=-200,\qquad (h^{1,1},h^{2,1})=(1,101).
\end{equation}
Unlike the free quotients of hypergeometric models considered in~\cite{McGovern:2024kno}, $X$ is simply connected. It
arises as the smoothing of a 50-nodal double cover of $B_5$ whose non-commutative resolution was studied
in~\cite{Katz:2022lyl}.

The periods of the mirror family are annihilated by the operator AESZ~\#51~\cite{Almkvist:2005qoo}, with $\theta=z\,\partial_z$,
\begin{equation}\label{eq:aesz51-L}
\mathcal L=\theta^4-4z\,(4\theta+1)(4\theta+3)(11\theta^2+11\theta+3)-16z^2(4\theta+1)(4\theta+3)(4\theta+5)(4\theta+7).
\end{equation}
It is not of hypergeometric type: its holomorphic period at $z=0$,
\begin{equation}
\omega_0(z)=\sum_{n\ge0}\binom{4n}{2n}\binom{2n}{n}\,A_n\,z^n,\qquad A_n=\sum_{k=0}^n\binom nk^2\binom{n+k}k,
\end{equation}
is the Hadamard product of a hypergeometric sequence with the Ap\'ery numbers $A_n$. The operator has three types of
singular points: a point of maximal unipotent monodromy at $z=0$ corresponding to the large volume limit of $X$; 
a pair of conifold points at the roots $\alpha_\pm=(-11\pm5\sqrt5)/128$ of $\Delta(z)=1-704z-4096z^2$, 
where a single hypermultiplet becomes massless; and the point $z=\infty$, 
with local exponents $(\tfrac14,\tfrac34,\tfrac54,\tfrac74)$. 
Although two pairs of the exponents differ by an integer, the local solutions have no logarithms and the monodromy has order four, corresponding to a  Gepner orbifold point.

\subsection{Direct integration to genus 60}\label{sec:aesz51-di}

Reaching high genus requires the reduced recursion of Section~\ref{sec:methods-di}, presented in~\cite{CYCLOPS:reduced},
in the polynomial formulation of~\cite{Yamaguchi:2004bt,Hosono:2007vf}, where the genus-$g$ amplitude is\footnote{Here $v_1,v_2,v_3$ denote the generators of the BCOV ring, not to be confused with the Chern classes $v_i$.} 
$F^{(g)}=Y^{1-g}P^{(g)}(v_1,v_2,v_3;z)+f_g(z)$ with $Y=z^3C_{zzz}$. For AESZ~\#51 the original recursion already becomes
expensive at moderate genus, while the reduced one reaches genus 60. 
The two recursions agree on all invariants up to genus 25, the highest genus reached with the original one.

The holomorphic ambiguity $f_g(z)$, the sum of a polynomial of degree $2g-2$ in $z$ and of terms with poles of
order up to $2g-2$ at the two conifold points, has $6g-5$ unknown coefficients. 
The conifold gap at the two roots $\alpha_\pm$ imposes $4g-4$
conditions~\cite{Huang:2006hq}, and the constant map contribution at large volume one more. 
At $z=\infty$ we require that $F^{(g)}$, in the
frame of the two local periods with the smallest exponents, be regular. This condition is not automatic when the
exponents are resonant, but it holds and imposes $2g-2-\lfloor\frac{g-1}2\rfloor$ further conditions. The
remaining $\lfloor\frac{g-1}2\rfloor$ coefficients are fixed by the vanishing of GV invariants above the Castelnuovo
bound, which supplies about $\sqrt{20g}$ conditions at genus $g$. This counting
holds up to genus 60 and fails first at genus 61. Direct integration therefore reaches $g_{\max}=60$, and the actual
computation confirms this: all boundary conditions are consistent, those up to genus 58 are overdetermined, and all GV
invariants are integers. The full table of GV invariants, for $g\le60$ and $d\le30$, is available in the
repository~\cite{CYCLOPS:repo}.

\subsection{The generating series of MSW invariants}\label{sec:aesz51-msw}

For one unit of D4-brane charge, the generating series $h_\mu(\tau)=\sum_{n\ge0}c_{\mu,n}\,\mathrm{q}^{n-\Delta_\mu}$ is a
vector-valued modular form of weight $-\tfrac32$, with components $\mu\in\Z/10\Z$ subject to $h_{-\mu}=h_\mu$, and
\begin{equation}
(\Delta_0,\dots,\Delta_5)=\Big(\frac{37}{12},\frac{38}{15},\frac{173}{60},\frac{32}{15},\frac{137}{60},\frac73\Big).
\end{equation}
There are 19 polar coefficients, those with $n<\Delta_\mu$, while the space of modular forms with this polar structure has
dimension 17, so that modularity predicts two linear relations among the polar coefficients. We compute them from the GV
invariants by the wall-crossing formula \eqref{eq:thm1} of Theorem~1 of~\cite{Alexandrov:2023zjb}, which expresses PT invariants of high
degree near the Castelnuovo bound in terms of PT invariants of lower degree and of MSW invariants. 
Evaluating it at every degree and spectral flow within its range of validity, with the PT invariants
obtained from our GV invariants, determines all 19 polar coefficients and 24 non-polar ones. The polar coefficients
satisfy both relations, and the resulting modular form is unique. Its expansion begins with, polar terms underlined,
\begin{equation}\label{eq:aesz51-h}
\begin{split}
h_0&=\mathrm{q}^{-\frac{37}{12}}\big(\underline{7-1200\,\mathrm{q}+97513\,\mathrm{q}^2-2702320\,\mathrm{q}^3}
-852068030\,\mathrm{q}^4+\dots\big),\\
h_1&=\mathrm{q}^{-\frac{38}{15}}\big(\underline{0+4600\,\mathrm{q}-720360\,\mathrm{q}^2}-23758080\,\mathrm{q}^3+\dots\big),\\
h_2&=\mathrm{q}^{-\frac{173}{60}}\big(\underline{0+15\,\mathrm{q}-204480\,\mathrm{q}^2}+32942410\,\mathrm{q}^3+\dots\big),\\
h_3&=\mathrm{q}^{-\frac{32}{15}}\big(\underline{0+7360\,\mathrm{q}+16470760\,\mathrm{q}^2}-2287585520\,\mathrm{q}^3+\dots\big),\\
h_4&=\mathrm{q}^{-\frac{137}{60}}\big(\underline{10-2400\,\mathrm{q}+1202115\,\mathrm{q}^2}-2135639840\,\mathrm{q}^3+\dots\big),\\
h_5&=\mathrm{q}^{-\frac73}\big(\underline{0+5520\,\mathrm{q}-1087440\,\mathrm{q}^2}-3822611408\,\mathrm{q}^3+\dots\big).
\end{split}
\end{equation}
To our knowledge, this is the first simply connected one-parameter model of non-hypergeometric type for which the
generating series of MSW invariants has been determined.

\subsection{Checks}\label{sec:aesz51-checks}

Besides the two linear relations among the polar terms, the modular form reproduces all 24 non-polar coefficients
obtained independently from wall-crossing, so that 26 of the 43 computed coefficients test it. All 54 admissible
evaluations of the wall-crossing formula give mutually consistent results. The most polar coefficient
$c_{0,0}=7=\chi(\mathcal O_X(H))$ is the expected index of the D6-anti-D6 bound state. 
Besides, the GV invariants at the Castelnuovo bound in degrees 30 and 40, $259$ and $469$ take the values expected from~\cite[Eq.(3.26)]{Alexandrov:2023zjb}. 
All 72 invariants with $g\le10$ and $d\le11$ agree with the sums of the $\Z_2$-refined invariants of the non-commutative
resolution of the nodal double cover~\cite{Katz:2022lyl}. Finally, the GV invariants of highest genus in low degree are
reproduced by Euler characteristics of Hilbert schemes of rational curves on $B_5$, and those in degree $10k$ by complete
intersections in $X$, independently of the boundary conditions and of modularity. Conversely, the modular form predicts
GV invariants beyond genus 60 near the Castelnuovo bound, which would allow direct integration to proceed up to genus 80.
Details are given in~\cite{CYCLOPS:aesz51}.

\section{Filling the conifold gap for \texorpdfstring{$X_{3,2,2}$}{X322}}\label{sec:x322}

In this section, we use the light branes at the pseudo-hybrid point of $X_{3,2,2}$ to propose boundary conditions for
direct integration. The resulting GV invariants, together with sheaf-theoretic computations and wall-crossing, determine
a candidate generating series of rank 1 MSW invariants. The series in turn supplies the last boundary condition needed
to reach genus 42. Details are given in~\cite{CYCLOPS:x322}.

\subsection{Geometry and the light sector}\label{sec:x322-geom}

Let $X=X_{3,2,2}\subset\PP^6$ be the complete intersection of a cubic and two quadrics. The hyperplane class $H$
generates its Picard group, with
\begin{equation}
\kappa=H^3=12,\qquad c_2(X)\cdot H=60,\qquad \chi(X)=-144.
\end{equation}
The mirror periods satisfy the hypergeometric equation~\cite{Huang:2006hq}
\begin{equation}
\left[\theta^4-432z\,(\theta+\tfrac13)(\theta+\tfrac12)^2(\theta+\tfrac23)\right]\omega=0,
\qquad \theta=z\,\partial_z.
\end{equation}
Besides the large-volume point $z=0$ and the ordinary conifold at $432z=1$, there is a pseudo-hybrid point at
$z=\infty$. Its local exponents are $(\tfrac13,\tfrac12,\tfrac12,\tfrac23)$, with a logarithmic solution at the
repeated exponent. Set $\psi=(432z)^{-1}$ and fix a branch of $\psi^{1/6}$.
In the holomorphic frame at infinity
of~\cite{Huang:2006hq}, we use the flat coordinate $s=\omega_{1/2}/\omega_{1/3}\sim\psi^{1/6}$, where the periods $\omega_{1/2}$, $\omega_{1/3}$ are determined by their leading behaviour
 expansions
\begin{equation}
\omega_{1/3}(\psi)=\psi^{1/3}\left(1+\frac{2}{75}\,\psi+O(\psi^2)\right),\qquad
\omega_{1/2}(\psi)=\psi^{1/2}\left(1+\frac{9}{140}\,\psi+O(\psi^2)\right).
\end{equation}

Aspinwall and Plesser proposed that an $SU(2)$ gauge theory becomes light at this boundary~\cite{Aspinwall:2009qy}.
We build on this proposal and identify branes that lead to seven fundamental hypermultiplets that couple to this gauge theory.
Geometrically, these branes arise from the seven degenerate members of the pencil of quadrics that is spanned by the two defining equations of degree two of $X_{3,2,2}$.
Each gives two spinor branes on $X$ of the same primitive
electric charge $e$, while the moving family over the pencil has charge $2e$~\cite{KuznetsovQuadric,CYCLOPS:x322}.
Continuation of the integral periods shows that the physical norms of their central charges vanish at the boundary.
The reduced protected indices in this sector are $14$ at $e$ and $-2$ at $2e$, as expected for the weights of
seven fundamental hypermultiplets and the roots of $SU(2)$. The logarithmic running of the electric coupling is
consistent with an infrared-free four-dimensional $\mathcal N=2$ gauge sector with this matter content~\cite{CYCLOPS:x322}.

\subsection{Subleading poles at the pseudo-hybrid point}\label{sec:x322-poles}

At infinity, the holomorphic amplitude, normalized by $\kappa^{g-1}\omega_{1/3}^{2g-2}$, has singular part
\begin{equation}\label{eq:x322-poles}
F_g^\infty(s)=\sum_{j=0}^{\lfloor(g-2)/3\rfloor} c_{g,j}\,s^{2-2g+6j}+O(1),\qquad g\ge2.
\end{equation}
The one-loop gravitational threshold of the light states reproduces the known leading pole~\cite{Huang:2006hq,Douaud:2024khu},
\begin{equation}
c_{g,0}=\frac{B_{2g}}{2g(2g-2)}\left(\frac{14}{6^{2g-2}}-\frac{2}{12^{2g-2}}\right).
\end{equation}
The first subleading pole appears at genus five, and the second at genus eight. We propose to compute them by
localization in the light gauge theory~\cite{Nekrasov:2002qd}. The one-instanton weight is proportional to $s^3$,
and the odd instanton sectors cancel for massless matter in the graviphoton background. The two-instanton sector
therefore gives the first subleading family. Fixing the instanton scale with $c_{5,1}$ yields
\begin{equation}
c_{g,1}=\frac{g-3}{2^{4g}3^{2g-6}},\qquad g\ge5.
\end{equation}
The second family receives both the connected four-instanton contribution and insertions of protected chiral
interactions~\cite{Marshakov:2006ii}. The latter are fixed by regular terms of the CY amplitudes at genera zero
through three. Matching higher interactions
to regular terms at lower genus gives a recursion for the remaining pole families~\cite{CYCLOPS:x322}.

\subsection{Direct integration and the generating series of MSW invariants}\label{sec:x322-msw}

The GV data available in~\cite{Alexandrov:2023zjb} were insufficient to fix the rank 1 MSW series. The genus-$g$
holomorphic ambiguity has $3g-2$ coefficients. The constant map and the conifold gap leave $g-1$ undetermined.
The infinity poles in~\eqref{eq:x322-poles} and the Castelnuovo vanishings of Section~\ref{sec:methods-di} fix
these through genus 36. At genus 37 one further condition is needed. The hyperplane index $7$ gives
$\GV_{24}^{(37)}=133$ by wall-crossing~\cite[Eq.~(4.29)]{Alexandrov:2023zjb}, and genus 38 then requires only the
boundary and vanishing conditions.

For one unit of D4-brane charge, the series $h_{1,\mu}$ \eqref{eq:hrmu} has seven independent components,
with $\mu\in\Z/12\Z$ and $h_{1,-\mu}=h_{1,\mu}$. The space of weight $-\tfrac32$ modular forms with the
required polar behavior has dimension 20, while there are 21 polar coefficients~\cite[\S5.1]{Alexandrov:2023zjb}.
Sheaf geometry fixes fifteen coefficients, including nine vanishings. The nonzero contributions come from the
structure sheaf of a hyperplane section and its one-point ideal, the conics and plane cubics, and two sectors
associated with the spinor branes. The sectors associated with maximal-genus curves of degrees four and five give
two more coefficients from low-genus GV invariants. In each case the moduli space is a $\PP^2$ bundle over the
corresponding stable-pair moduli space, with fibre the hyperplanes containing the curve.
Three applications of the wall-crossing formula~\eqref{eq:thm1}, using GV data through genus 37, supply the
remaining conditions. The sheaf bounds needed for these applications are proved for $X$ in~\cite{CYCLOPS:x322}.
The twenty conditions fix the modular form uniquely and predict the remaining polar coefficient. The component with
$\mu=0$ begins with
\begin{equation}
h_{1,0}=\mathrm{q}^{-3}\big(\underline{7-864\,\mathrm{q}+50040\,\mathrm{q}^2}-228736\,\mathrm{q}^3+\dots\big),
\end{equation}
where the polar terms are underlined. In work in progress~\cite{CYCLOPS:Dconstructing}, we develop a complementary approach for computing the polar coefficients in terms
of D6–anti-D6 bound-states, providing an independent (albeit less rigorous) derivation.

\subsection{Checks and extension to genus 42}\label{sec:x322-checks}

Between genera 14 and 39, all 55 subleading poles omitted from the fit at their own genus agree with the proposed
boundary law. The genus-38 amplitude also reproduces the wall-crossing prediction $\GV_{25}^{(38)}=68400$ without
using it as a boundary condition. The geometric indices and wall-crossing provide the additional conditions through
genus 41. At genus 42, the 25 Castelnuovo vanishings and 14 infinity poles leave two coefficients. The geometric
vanishing $\GV_{26}^{(42)}=0$ and the modular prediction $\GV_{27}^{(42)}=101632272$ fix them. The resulting GV
invariants are integral for $g\le42$ and $d\le50$, and are available in the repository~\cite{CYCLOPS:repo}.

\section{Rank 2 MSW invariants for the quintic threefold}\label{sec:h2x5}

In this section we determine the generating series of MSW invariants with two units of D4-brane charge on the quintic
threefold, a mock modular form of depth one. All its polar terms are obtained by wall-crossing in tilt stability,
using only proven Bogomolov--Gieseker type inequalities, and admit a transparent interpretation in terms of
D6-anti-D6 bound states. The details are given in~\cite{CYCLOPS:h2polarX5}.

\subsection{Earlier work}\label{sec:h2x5-earlier}

The quintic hypersurface $X_5\subset\PP^4$, with
\begin{equation}
\kappa=H^3=5,\qquad c_2(X)\cdot H=50,\qquad \chi(X)=-200,
\end{equation}
is the most studied compact CY threefold, following the advent of mirror symmetry~\cite{Candelas:1990rm}. 
Its GV invariants are computable by direct integration up to genus 53,
using the conifold gap, regularity at the Gepner point and the vanishing of GV invariants above the Castelnuovo bound~\cite{Huang:2006hq}. The spectrum
of D-brane bound states near large volume was explored in~\cite{Brunner:1999jq}
and matched to the conformal field theory description near the  Gepner point~\cite{Recknagel:1997sb}. 
Its moduli dependence was studied using split attractor flows in~\cite{Denef:2001xn}. 
For one unit of D4-brane charge, Gaiotto,
Strominger and Yin~\cite{Gaiotto:2006wm} were able to determine the first
few terms in the generating series of MSW invariants and find a 
vector-valued modular form interpolating them. On the mathematical side, 
stability conditions near large volume were constructed by \cite{Bayer:2011xb}, subject
to a conjectural inequality later proved by Li~\cite{Li:2018rlj}.
Using wall-crossing in the space of tilt stability conditions, the present authors~\cite{Alexandrov:2023zjb} 
were able to compute many terms in the
generating series $h_1$ rigorously, confirming the modular  form conjectured
in~\cite{Gaiotto:2006wm}. Several of the polar terms have now been determined independently using a Tyurin degeneration~\cite{Sheshmani:2026a,Sheshmani:2026hkl}.
For two units of D4-brane
charge, an Ansatz for the depth-one vector-valued mock modular form 
was constructed in~\cite[Section~5]{Alexandrov:2022pgd}, reducing
the problem to the determination of an ordinary weak modular form. 
Unfortunately, the rank $-1$
wall-crossing theorem used in~\cite{Alexandrov:2023ltz} for $X_{10}$ and $X_8$
was not sufficient to determine all polar terms. Here we use Xu's stronger 
Bogomolov--Gieseker inequality~\cite{Xu:2025bg} to make progress and compute all polar coefficients.

\subsection{Polar terms and D6-anti-D6 bound states}\label{sec:h2x5-polar}

For D4-brane charge $r=2$, the residue $\mu$ of the D2-brane charge lives in $\Z/10\Z$, with $h_{2,-\mu}=h_{2,\mu}$, so that
there are six independent components $\mu=0,\dots,5$. The maximal invariant D0-brane charge is $\hat
q_0^{\max}=\frac{35}6$, and there are six polar terms in each component, 36 in all. Up to twists by $\cO(H)$, they correspond to the classes
$v_{D,j}=(0,2H,\ch_2,\ch_3)$ with
\begin{equation}\label{eq:vDj}
H\cdot\ch_2=D,\qquad \ch_3=\tfrac53-j,\qquad \mu\equiv-D\ (\mathrm{mod}\ 10),\qquad
\hat q_0=\tfrac{35}6-j-\tfrac{D^2}{20},
\end{equation}
where $0\le D\le5$ and $j$ runs over six consecutive integers. We denote by $h_{2,\mu}$ the generating series of
rational invariants $\bar\Omega_{2,\mu}(\hat q_0)$, and by $h^{\rm int}_{2,\mu}$ that of the integer invariants. They differ
only when the charge is twice a charge of D4 charge one, which requires $\mu$ odd, in which case
$\bar\Omega_{2,\mu}(\hat q_0)=\Omega_{2,\mu}(\hat q_0)+\frac14\,\Omega_{1,(\mu+5)/2}(\frac{\hat q_0}2)$.

For each polar class $v_{D,j}$, we follow a path in the space of tilt stability conditions $\nu_{b,w}$ at fixed small
$|b|$, from large volume down to a chamber where semistable objects of class $v_{D,j}$ are excluded. Instead of the BMT
inequality on the whole region $U$, we only use it in the region where it was proven by Li~\cite{Li:2018rlj}, together
with the stronger Bogomolov--Gieseker type inequalities of~\cite{Li:2018rlj,Xu:2025bg}. The result is a closed formula
for each of the 36 polar coefficients, in terms of DT invariants $\DT(0,m)$ of D0-branes, PT and DT invariants of degree
at most 7, and the two PT invariants $\PT(13,-19)$ and $\PT(14,-22)$. All of them are determined by GV invariants of
genus at most 27, which have been known since~\cite{Huang:2006hq}.

On every wall crossed along the way, $v_{D,j}$ splits into constituents of non-zero D6-brane charge: D6-branes carrying a
flux, described by twisted ideal sheaves $I_C(kH)$, and anti-D6-branes, described by shifted derived duals of twisted
stable pairs, or the trivial anti-D6-brane $\cO_X[1]$. Every polar coefficient therefore counts bound states of D6 and
anti-D6-branes, in the spirit of~\cite{Denef:2007vg}. Most walls are two-centre walls, where one D6-brane with flux
$H$, carrying a curve of degree $a$ and D0-charge $m$, binds to one anti-D6-brane with flux $H$, carrying a curve of degree
$z=a+D$ and D0-charge $n$. Each contributes the two-centre degeneracy times the product of the DT invariant of the
D6-brane and the PT invariant of the anti-D6-brane, so that for the class $v_{D,j}$
\begin{equation}\label{eq:DMX5}
\bar\Omega_{2,\mu}(\hat q_0)=\sum_{a\ge0}(-1)^{K-1}K\sum_{m+n=j-2a-D}\DT(a,m)\,\PT(a+D,n)+\dots,
\qquad K=15-j-2a-D,
\end{equation}
where the dots denote the contributions of the last wall, which carries multi-centre bound states. For most polar
classes only the first term, $a=0$, is present, and the dots vanish. The two-centre terms are those kept in the Ansatz
of~\cite[(5.20)]{Alexandrov:2022pgd}. For instance, the most polar coefficient is
$\bar\Omega_{2,0}(\frac{35}6)=15=\chi(\cO_X(2H))$, and the next one is $\bar\Omega_{2,0}(\frac{29}6)=-14\,\DT(0,1)=-2800$,
where a single D0-brane is bound to the D6-brane. The remaining terms come from bound states with more than two
centres, such as a $\mathrm{Gr}(3,6)$ fibration over $X$, which binds three D6-branes to an object of rank $-3$, or a
representation of the 5-Kronecker quiver, with two D6-branes bound to two anti-D6-branes. The most intricate case is
$\bar\Omega_{2,4}(\frac1{30})$. Besides a two-centre term, it receives contributions from a D6-brane with flux $2H$ bound to
an anti-D6-brane, corrected by three-centre configurations involving a D4-brane on a hyperplane section, and from a pair
of D6-branes at threshold, sharing a D2-brane wrapped on a line, bound to two anti-D6-branes.

Independently, the polar terms can be obtained from the available GV invariants by other wall-crossing relations. The rank $-1$ wall-crossing
theorem~\eqref{eq:thmr} with $r=2$ determines nine of them. Twenty more follow from wall-crossing formulas along the
ray $b=0$, sixteen of them for the classes $v_{D,j}$ 
in terms of DT and PT invariants of degree at most 4, and four through the framed classes $\cO_X(-nH)-v_{D,j}$ with $n=1,2$, which involve PT invariants of degree 25 to 32. The two
derivations agree on all 29 polar terms they share.

\subsection{The mock modular generating series}\label{sec:h2x5-mock}

Following~\cite[Section~5]{Alexandrov:2022pgd} and~\cite{Alexandrov:2023ltz}, the generating series takes the form
\begin{equation}\label{eq:h2X5}
h_{2,\mu}=h^{(0)}_{2,\mu}+(-1)^{\mu+1}\sum_{\mu_1=0}^{4}G^{(5)}_{\mu-2\mu_1+5}\,h_{1,\mu_1}h_{1,\mu-\mu_1},
\qquad
h^{(0)}_{2,\mu}=\eta^{-164}\sum_{\ell=0}^{5}f_\ell(E_4,E_6)\,D^\ell\vartheta_\mu,
\end{equation}
where $G^{(5)}$ is the image of the generating series of Hurwitz class numbers under a Hecke-like
operator~\cite{Alexandrov:2022pgd}, $\vartheta_\mu$ is a unary theta series of weight $\frac12$, $D$ the Serre
derivative, and $f_\ell$ a modular form of weight $80-2\ell$. This representation involves 40 free parameters, five of
which are removed by the absence of terms beyond the Bogomolov bound. The remaining 35-dimensional space is one dimension
short of the number of polar terms, so that mock modularity imposes one linear relation among them.

The 36 polar terms satisfy this relation and determine $h_2$ uniquely. Its expansion begins with, polar terms
underlined,
\begin{equation}\label{eq:h2X5exp}
\begin{split}
h_{2,0}&=\mathrm{q}^{-\frac{35}6}\Big(\underline{15-2800\,\mathrm{q}+253500\,\mathrm{q}^2-14808000\,\mathrm{q}^3
+700550075\,\mathrm{q}^4-33337210300\,\mathrm{q}^5}\\
&\hspace{4.2em}+3920368793650\,\mathrm{q}^6+905506353370750\,\mathrm{q}^7+\dots\Big),\\
h_{2,1}&=\mathrm{q}^{-\frac{347}{60}}\Big(\underline{0+0\,\mathrm{q}-34500\,\mathrm{q}^2+6261750\,\mathrm{q}^3
-549211250\,\mathrm{q}^4+43202895250\,\mathrm{q}^5}\\
&\hspace{4.2em}-2673876725875\,\mathrm{q}^6+3269173294891750\,\mathrm{q}^7+\dots\Big),\\
h_{2,2}&=\mathrm{q}^{-\frac{169}{30}}\Big(\underline{0+0\,\mathrm{q}+0\,\mathrm{q}^2-6092500\,\mathrm{q}^3
+1122865875\,\mathrm{q}^4-106923470750\,\mathrm{q}^5}\\
&\hspace{4.2em}+11178778392875\,\mathrm{q}^6+50076159409418000\,\mathrm{q}^7+\dots\Big),\\
h_{2,3}&=\mathrm{q}^{-\frac{323}{60}}\Big(\underline{0+0\,\mathrm{q}+0\,\mathrm{q}^2+5483250\,\mathrm{q}^3
-\tfrac{14310768375}4\,\mathrm{q}^4+548933500750\,\mathrm{q}^5}\\
&\hspace{4.2em}-94515272294125\,\mathrm{q}^6+350552818614281000\,\mathrm{q}^7+\dots\Big),\\
h_{2,4}&=\mathrm{q}^{-\frac{151}{30}}\Big(\underline{0+0\,\mathrm{q}+77625\,\mathrm{q}^2-18293625\,\mathrm{q}^3
+28015012000\,\mathrm{q}^4-6018459251750\,\mathrm{q}^5}\\
&\hspace{4.2em}-2927352568509250\,\mathrm{q}^6+683623937633209500\,\mathrm{q}^7+\dots\Big),\\
h_{2,5}&=\mathrm{q}^{-\frac{67}{12}}\Big(\underline{0-\tfrac{155}4\,\mathrm{q}+10800\,\mathrm{q}^2-1421000\,\mathrm{q}^3
+460250\,\mathrm{q}^4-439524971175\,\mathrm{q}^5}\\
&\hspace{4.2em}+196949599100990\,\mathrm{q}^6-\tfrac{169722352493832675}4\,\mathrm{q}^7+\dots\Big),
\end{split}
\end{equation}
and for the integer invariants
\begin{equation}\label{eq:h2X5int}
\begin{split}
h^{\rm int}_{2,1}&=\mathrm{q}^{-\frac{347}{60}}\Big(\underline{0+0\,\mathrm{q}-34500\,\mathrm{q}^2+6261750\,\mathrm{q}^3
-549211250\,\mathrm{q}^4+43202895250\,\mathrm{q}^5}\\
&\hspace{4.2em}-2673876421250\,\mathrm{q}^6+3269173294891750\,\mathrm{q}^7+\dots\Big),\\
h^{\rm int}_{2,3}&=\mathrm{q}^{-\frac{323}{60}}\Big(\underline{0+0\,\mathrm{q}+0\,\mathrm{q}^2+5483250\,\mathrm{q}^3
-3577694250\,\mathrm{q}^4+548933500750\,\mathrm{q}^5}\\
&\hspace{4.2em}-94515272009500\,\mathrm{q}^6+350552818614281000\,\mathrm{q}^7+\dots\Big),\\
h^{\rm int}_{2,5}&=\mathrm{q}^{-\frac{67}{12}}\Big(\underline{0-40\,\mathrm{q}+10800\,\mathrm{q}^2-1420800\,\mathrm{q}^3
+460250\,\mathrm{q}^4-439524985800\,\mathrm{q}^5}\\
&\hspace{4.2em}+196949599100990\,\mathrm{q}^6-42430588124912450\,\mathrm{q}^7+\dots\Big),
\end{split}
\end{equation}
while $h^{\rm int}_{2,\mu}=h_{2,\mu}$ for $\mu$ even. The modular forms $f_\ell$ and the coefficients up to $\mathrm{q}^{50}$
are given in~\cite{CYCLOPS:h2polarX5} and in the table of GV invariants of the quintic in the
repository~\cite{CYCLOPS:repo}.

\subsection{Checks}\label{sec:h2x5-checks}

Besides the single relation among the polar terms and the agreement between the two derivations of 29 of them, the
generating series passes the following tests. The fractions in the rational invariants cancel against the multi-cover
contributions, so that all 336 integer invariants up to $\mathrm{q}^{50}$ are integers, although the coefficients of
$h^{(0)}_2$ have denominators of order $10^{25}$. The same wall-crossing analysis gives four non-polar coefficients,
$\bar\Omega_{2,0}(-\frac16)$, $\bar\Omega_{2,0}(-\frac76)$, $\bar\Omega_{2,1}(-\frac{13}{60})$ and
$\bar\Omega_{2,2}(-\frac{11}{30})$, as polynomials in PT invariants of degree at most 15, and all four agree exactly
with~\eqref{eq:h2X5exp}. Finally, with $h_2$ as input, none of the 1047 relations of the rank $-1$ theorem with
$r\le2$ and degree up to 44 is violated.

\section{Rank 3 MSW invariants for \texorpdfstring{$X_{10}$}{X10}}\label{sec:h3}

In this section we determine the generating series of MSW invariants with three units of D4-brane charge on the
decantic threefold. By S-duality it is a mock modular form of depth two, and this is the first test of mock modularity
at depth two for D4-D2-D0 indices on a compact CY threefold. A similar structure arises for the generating series
of Vafa--Witten invariants of rank three on complex 
surfaces~\cite{Manschot:2017xcr,Bringmann:2018cov,Beaujard:2020sgs,Alexandrov:2020bwg}, which play the role of 
building blocks in our construction.
The details are given in~\cite{CYCLOPS:h3}.

\subsection{Setting}\label{sec:h3-setting}

The decantic $X_{10}$ is the hypersurface of degree 10 in the weighted projective space $\PP^4_{1,1,1,2,5}$, with
\begin{equation}
\kappa=H^3=1,\qquad c_2(X)\cdot H=34,\qquad \chi(X)=-288 .
\end{equation}
For D4-charge $r$ the residue $\mu$ of the D2-brane charge lives in $\Z/r\Z$, and $h_{r,-\mu}=h_{r,\mu}$. The generating
series $h_1$ is a modular form of weight $-\tfrac32$, fixed by its two polar terms~\cite{Alexandrov:2023zjb}, and $h_{2,\mu}$
is a mock modular form of depth one, fixed by its seven polar terms~\cite{Alexandrov:2023ltz}. For $r=3$ the maximal
invariant D0-brane charge is $\hat q_0^{\max}=\frac{43}8$, and there are eleven polar terms: six
for $\mu=0$ and five for $\mu=\pm1$. We denote by $h_{3,\mu}$ the generating series of rational invariants
$\bar\Omega_{3,\mu}(\hat q_0)$, and by $h^{\rm int}_{3,\mu}$ that of the integer invariants $\Omega_{3,\mu}(\hat q_0)$. They
differ only when the charge is three times a charge of D4 charge one, that is for $\mu=0$ and
$\hat q_0\in\frac{35}8+3\Z$, in which case $\bar\Omega_{3,0}(\hat q_0)=\Omega_{3,0}(\hat q_0)+\frac19\Omega_{1,0}(\frac{\hat q_0}3)$.

\subsection{Polar terms from wall-crossing}\label{sec:h3-polar}

Using the additional boundary conditions for direct integration furnished by the known generating series $h_1$ and $h_2$,
it is possible to compute GV invariants up to genus 95.
Applying to these data the wall-crossing theorem stated in Section~\ref{sec:methods-wc}
and proven in Appendix~A of~\cite{CYCLOPS:h3}, after specializing it to $r=3$, 
it turns out to be possible to determine ten of the eleven polar terms of $h_3$.
In fact, several of them are obtained from several relations, always with identical values, 
and the polar terms with $\mu=1$ and $\mu=-1$ follow from different relations, 
which tests the symmetry $\mu\to-\mu$. 
The last polar term, $\Omega_{3,0}(\frac38)$, is
reached within the range of the theorem only by relations requiring GV invariants beyond the available tables.
However, a refinement of the hypotheses of the theorem, also proven in \cite{CYCLOPS:h3}, 
allows us to get seven further relations that do not involve GV invariants beyond genus 95.
They directly give the required polar term, without using modularity, together with several non-polar coefficients.

\subsection{The mock modular generating series}\label{sec:h3-mock}

A solution of the modular anomaly equations for arbitrary D4-brane charge was found in~\cite{Alexandrov:2024wla}. 
For $\kappa=1$ and $r=3$, the solution reads
\begin{equation}\label{eq:h3AB}
h_{3,\mu}=h^{(0)}_{3,\mu}+2h_1\sum_{\nu=0,1}G^{(3)}_{2\mu-3\nu}\big((-1)^\nu h_{2,\nu-1}-H_\nu\,h_1^2\big)
+\tfrac19\,\mathfrak g_{3,\mu}\,h_1^3 .
\end{equation}
The three terms correspond to the splittings of the D4 charge
as $3$, $1+2$ and $1+1+1$. Here $H_\nu$ is the generating series of Hurwitz class numbers which also captures 
the modular anomaly of $h_2$, $G^{(3)}$ is a mock modular form of depth one built from Hurwitz class numbers
using a Hecke-like operator \cite{Alexandrov:2022pgd}, and
$\mathfrak g_3$ is, up to a power of the Dedekind eta function, the generating series of $SU(3)$ Vafa--Witten invariants
of $\PP^2$, which is a mock modular form of depth two~\cite{Manschot:2017xcr}. 
The only unknown is the weakly holomorphic modular form $h^{(0)}_{3,\mu}$. 
Given its weight and the multiplier system, it can be represented as 
\begin{equation}
h^{(0)}_{3,\mu}=\eta^{-138}\big(A(E_4,E_6)\,\vartheta_\mu+B(E_4,E_6)\,D\vartheta_\mu\big),
\end{equation}
where $\vartheta_\mu$ is a unary theta series of weight $\tfrac32$, $D$ the Serre derivative, and $A$, $B$ are modular
forms of weight 66 and 64. This representation involves twelve free parameters, 
but one is removed by the absence of a term beyond the Bogomolov bound.
The remaining eleven parameters are in bijection with the polar terms. 
Modularity therefore imposes no relation among the polar terms.  

All polar terms are found using \eqref{eq:thmr} as described above
and determine $h_3$ uniquely. Its expansion begins with, polar
terms underlined,
\begin{equation}\label{eq:h3exp}
\begin{split}
h_{3,0}&=\mathrm{q}^{-\frac{43}8}\Big(\underline{13-\tfrac{10313}3\,\mathrm{q}+441436\,\mathrm{q}^2-31770938\,\mathrm{q}^3
+\tfrac{5638620565}9\,\mathrm{q}^4+248116927923\,\mathrm{q}^5}\\
&\hspace{4.2em}-691524467182153\,\mathrm{q}^6+\tfrac{1576532165971681703}9\,\mathrm{q}^7+\dots\Big),\\
h_{3,1}&=\mathrm{q}^{-\frac{113}{24}}\Big(\underline{33-11500\,\mathrm{q}+3922539\,\mathrm{q}^2-706393619\,\mathrm{q}^3
+2725058408\,\mathrm{q}^4}\\
&\hspace{4.2em}+17303247371173\,\mathrm{q}^5+2553852683969084\,\mathrm{q}^6+\dots\Big),
\end{split}
\end{equation}
and for the integer invariants
\begin{equation}\label{eq:h3int}
\begin{split}
h^{\rm int}_{3,0}&=\mathrm{q}^{-\frac{43}8}\Big(\underline{13-3438\,\mathrm{q}+441436\,\mathrm{q}^2-31770938\,\mathrm{q}^3
+626513460\,\mathrm{q}^4+248116927923\,\mathrm{q}^5}\\
&\hspace{4.2em}-691524467182153\,\mathrm{q}^6+175170240663489972\,\mathrm{q}^7+\dots\Big),
\end{split}
\end{equation}
while $h^{\rm int}_{3,\pm1}=h_{3,\pm1}$.

\subsection{Checks and consequences}\label{sec:h3-checks}

The most polar coefficient is $\Omega_{3,0}(\frac{43}8)=13=\chi(\mathcal O_X(3H))$, the index of the bound state of a
D6-brane carrying three units of flux with an anti-D6-brane. Several polar terms are also obtained independently from
rank-two DT invariants and the wall-scanning algorithm. In particular, the second one, $\Omega_{3,0}(\frac{35}8)=-3438$, involves a
rank-two invariant equal to one, the index of the cokernel of $\mathcal O_X(-H)\to\mathcal O_X^{\oplus3}$, a stable
representation of the 3-Kronecker quiver with dimension vector $(1,3)$. It describes three D6-branes bound to an
anti-D6-brane with one unit of flux, which fill the three arrows of the quiver. The mock modular form predicts the first non-polar coefficient
$\Omega_{3,1}(-\frac7{24})=27\,\Omega_{3,0}(\frac38)+10604090317252$, and both sides, determined independently by
wall-crossing, agree exactly. The fractions in the rational invariants cancel against the multi-cover contributions, so
that all integer invariants computed are indeed integers. Conversely, $h_3$ provides boundary conditions which 
allow direct integration on $X_{10}$ to proceed from genus 95 to genus 120.

\section{Summary and discussion}\label{sec:discussion}

In this note we have presented several new results on enumerative invariants of one-parameter compact CY threefolds, with primary focus on MSW invariants counting D4-D2-D0 indices:
\begin{itemize} 
\item Thanks to algorithmic improvements, we were able to push the direct integration method for a non-hypergeometric model (AESZ 51) to sufficiently high genus to determine and test the modularity of the generating series of rank 1 MSW invariants.
\item  By identifying the singularity structure at the pseudo-hybrid point in terms of effective topological couplings, we were able to achieve the same  for the hypergeometric model $X_{3,2,2}$, which had resisted earlier attempts.
\item  For the quintic threefold, using wall-crossing through the space of tilt stability conditions and proven Bogomolov--Gieseker type inequalities, we obtained all polar terms of the generating series of
rank 2 MSW invariants as counts of D6-anti-D6 bound states, and determined its depth-one mock modular form uniquely.
\item Finally, thanks to an extended version of the wall-crossing theorem of \cite{Alexandrov:2023zjb} allowing for contributions from D4-branes of any charge $r>0$, we were able to compute sufficiently many terms in the generating series of rank 3 MSW invariants for the decantic $X_{10}$, to test the depth-two mock modular properties and determine the full generating series. 
\end{itemize}
These results 
confirm, with flying colors, the predictions of S-duality for D4-D2-D0 indices on compact CY threefolds, and go significantly beyond what could be achieved before the advent of AI tools. Needless to say, they rely on previous work by many humans, including the authors of this note. We are in the process of  digesting further, checking and writing up these and other results.

\medskip

Many questions in this area remain open, some of which we are currently investigating. One glaring open question is of course to clarify (and prove) the mathematical origin of the modularity of rank 0 DT invariants. Connections to Noether-Lefschetz theory and vertex operator algebras naturally come to mind~\cite{Gholampour:2013hfa,Feyzbakhsh:2023dvv}. Another important question is to transfer our understanding of the chamber structure along the slice of weak stability conditions to the physical $\Pi$-stability slice, and clarify the relation between the BMT vanishing chamber and the attractor chamber for polar states~\cite{Alexandrov:2023ltz}.
More generally, one would like to be able to compute BPS indices directly, rather than through wall-crossing. On the topological string side, the singularity structure at pseudo-hybrid points and K-points is still poorly understood, despite some recent claims in the literature. 
The connection between DT invariants and Stokes factors in Borel resummations of the perturbative free energy is also tantalizing. Finally, multi-parameter models, such as 
K3-fibered threefolds and genus one fibrations, offer a much richer structure, where S-duality interacts with the monodromy properties of periods, shedding light on the mathematical origin of modularity of MSW invariants, at the cost of more complicated wall-crossing structures.  
\begin{center}
\greekkey{5}
\end{center}
Further results on these and related questions will be posted on the public repository~\cite{CYCLOPS:repo} once they
reach a satisfactory level of internal vetting and presentation, and released in due time as full-fledged articles or technical notes.
We hope that this way of separating the announcement of results from their final publication will help preserve the
quality of the scientific literature at a time when AI tools are rapidly changing how research is done, and that
colleagues in other fields may find it useful to adopt similar practices.

\section*{Acknowledgements}
We thank  Andr\'es Collinucci, Cesar Fierro Cota, Amir-Kian Kashani-Poor, Pyry Kuusela, Joseph McGovern,
Elliot Morgensztern and Emanuel Scheidegger for discussions.
SA and BP thank TIFR Mumbai and ICTS Bangalore for their kind hospitality and stimulating atmosphere while this work was completed. We acknowledge support from Anthropic under their AI for Science programme. Claude Code and Open AI Codex were used for
generalizing the wall-crossing theorem from \cite{Alexandrov:2023zjb,Alexandrov:2023ltz}, coding the reduced recursion method and wall-crossing algorithms, setting up the repositories and for preparing preliminary drafts. S.F. acknowledges support from
the Royal Society (URF/R1/23119). A.K.'s research is supported by the Leverhulme Grant LIP LIP-2023-007 “Quantum Geometry and Arithmetic”.

\bibliographystyle{utphys}
\bibliography{cyclops}

\end{document}